# Focus-free beam divergence control for optical ground stations using a corner cube in double pass

Nils Frederik Hasselmann

[redacted]*, Oberpfaffenhofen, Germany*

**Abstract.** Optical ground stations need a wide beam to acquire a satellite and a narrow beam to communicate with it. Changing the divergence during a link is difficult, because moving optics tend to steer the beam and high laser power rules out many adaptive components. We present a concept in which a solid corner cube with uncoated reflecting faces moves between two fixed lenses, the first of which is aspheric. A travel of 55.5 mm changes the full divergence behind a telescope of 0.8 m between the diffraction limit of about 3 µrad and 1 mrad. The beam passes the cube twice, retraced by a fixed plane mirror and routed by polarisation. This folded path is known, and in it sideways motion and tilt of the cube do not steer the output. New to our knowledge is the version for high-power uplinks: the beam diverges throughout and never forms a focus inside the mechanism, and the reflecting faces of the cube need no coating. We report ray tracing, a polarisation analysis and a Monte Carlo tolerance analysis with realistic surface errors. In 95 % of the simulated cases the wavefront error over the telescope pupil stays below about 58 nm rms. A single retarder, designed for the phase shifts of the cube, reduces the light that returns to the laser in the wrong polarisation to about $10^{-6}$ for ideal parts and to about $10^{-3}$ with realistic tolerances and low-stress glass. All results are numerically computed; however, a laboratory set-up fashioned from catalogue parts is proposed for verification of the concept.

## 1. Introduction

Free-space optical links between ground and space offer high data rates in a licence-free part of the spectrum [1], [2]. The narrow beam that provides the gain is also the main difficulty: before a link exists, the uncertainty of the satellite position can be far larger than a diffraction-limited beam [1]. The ground station therefore illuminates this region with a wide beam or scans it, and changes to a narrow beam once both terminals track each other.

The best divergence is a compromise, since a wide beam shortens the search but lowers the irradiance at the satellite. In the presence of vibration the average acquisition time has a minimum at a certain divergence [3], and scan path, overlap and divergence have to be matched to the vibration [4]. After acquisition, the best divergence still depends on the pointing error and on scintillation [5]. For an uplink from the ground, turbulence and the point-ahead angle add effects that change with elevation and between day and night [6]. A divergence that can be set continuously during the link is therefore more useful than two fixed beams, and it allows one laser and one aperture to serve as beacon and as communication beam.

Several solutions have been conceived to address this issue [7]. A lens group moved along the axis has been demonstrated in a compact prototype for laser communication terminals [8]. A pair of wedges changes the optical path between fibre and collimator with little boresight error [9]. Lenses with variable focus have been used in links without a beacon [10], and a patented terminal uses a movable or a liquid lens to change between acquisition and communication [11]. Deformable mirrors shift the focus of kilowatt-class lasers in material processing [12], and phase plates of the Alvarez type are a further option [13].

New requirements on ground stations are hard to meet with these solutions. Uplinks of the kilowatt class have already been operated [2]. At such power, membrane lenses and liquid crystals are difficult to use, and an internal focus should be avoided. At the same time the divergence has to change during a running link without realignment, while pointing, wavefront quality, polarisation and transmission are preserved. The European Space Agency has recently invited tenders for a mechanism of this kind [14]. A lens on a precision guide has a basic weakness here: every sideways error of the guide steers the beam, so that the guide sets the pointing error.

A corner cube is a natural candidate for a moving element that does not steer the beam. It has been used in interferometers since 1948 [15]. If a fixed mirror sends the light back through the cube, the path changes by four times the displacement, and tilt and shear errors disappear [16]. Such retracing is established in displacement interferometry [17]. Related arrangements have been patented for changing a beam. A moving mirror in a path folded by a corner cube or a roof prism changes the vergence of a beam in an all-reflective system [18]. A translated corner cube with a dihedral prism as return element controls the divergence of a laser projector, and the second pass cancels the displacement caused by sideways motion and rotation of the cube [19]. Laser radars move a corner cube to focus on their target. One such patent combines the cube with a fixed plane mirror and states the same insensitivity [20]; related ones describe further focus mechanisms [21] and a layout with a polarising beam splitter, a quarter-wave plate and a fixed return mirror [22]. The phase shift on total internal reflection at one face of the cube has also been used to convert the polarisation in such a system [23].

The folded path and its insensitivity to the motion of the cube are therefore not new. To our knowledge, the following has not been published: (i) its use for controlling the divergence of a high-power uplink with a beam that diverges at every point and has no real focus in the mechanism; (ii) a cube with three uncoated reflecting faces in this path, where a single retarder, designed for the phase shifts of all six reflections, completes the rotation of the polarisation; and (iii) a quantitative analysis of pointing, wavefront error and polarisation for this configuration, including surface errors and tolerances. This paper describes the concept, the methods and the calculated performance, and proposes a laboratory test.

## 2. Concept

### 2.1 Optical layout

Figure 1 shows the layout. A collimated beam at 1550 nm with a $1/e^2$ diameter of 10 mm meets lens 1, a negative lens with a focal length of −179 mm and one aspheric surface. The beam now diverges slowly. A polarising beam splitter reflects it through a retarder towards a solid corner cube of fused silica. After three total internal reflections the beam leaves the cube antiparallel to its input on the opposite side of the cube axis. There it meets a fixed plane mirror at normal incidence and returns through the cube. This mirror is a coated disc with a diameter of 32.6 mm on a glass plate, the mirror plate. It is the stop of the system: it reflects all the light that the telescope pupil can accept, whereas the rim of the beam passes beside it through the glass plate into a beam trap (Section 2.4). The second pass through the retarder completes the rotation of the polarisation, and the beam splitter transmits the beam to lens 2, a negative lens of −883 mm that sets the opening angle for the telescope. Seen from the telescope, the beam comes from a virtual focus near the telescope focus.

The asphere on the concave side of lens 1 corrects the spherical aberration of the lens pair. The beam on lens 1 is small and does not change when the cube moves, so that one fixed surface corrects the whole travel. The surface departs by less than 0.5 µm from the best-fitting sphere over a diameter of 14 mm. Lens 2 remains spherical.

Only the cube moves, along the $x$ axis of the coordinate frame in Fig. 1. Its position $x$ (in mm) is zero where the cube is closest to the beam splitter (near position) and grows away from it up to $x_{\text{max}}$ = 55.5 mm (far position). A displacement $x$ increases the path between the two lenses by $4x$, because the beam crosses the gap in front of the cube four times. In the far position the virtual focus coincides with the focus of the telescope and the divergence is smallest. In any other position the path is shorter, and in the paraxial approximation the virtual focus is shifted along the beam axis by

$$\Delta s = 4\,(x_{\text{max}} - x)\,u_1^2 / [u_2(x)\,u_2(x_{\text{max}})] \tag{1}$$

Here $\Delta s$ is the shift in mm, $u_1$ is the half opening angle of the beam between the lenses and $u_2(x)$ that behind lens 2 at the position $x$, both in rad. All calculated opening and divergence angles refer to the $1/e^2$ width of the beam. For a telescope of focal length $F$ (in mm) the full divergence angle $\theta$ on the sky (in rad) follows in the geometrical limit as

$$\theta = 2\,u_2(x)\,\Delta s / F = 8\,(x_{\text{max}} - x)\,u_1^2 / [u_2(x_{\text{max}})\,F] \tag{2}$$

The divergence is therefore linear in $x$. The design has to cover the range from the diffraction limit, about 3 µrad, to a full divergence of 1 mrad, and a travel of 55.5 mm is sufficient for this. Such a wide beam is needed in practice: a satellite that is known only to be within a region about 1 km wide, at a distance of 1000 km, requires a full angle of more than 1 mrad [1], and a ground station for the Micius satellite used a beacon of 1.2 mrad [24]. The analysis assumes a Ritchey–Chrétien telescope with an aperture of 0.8 m, the size of an existing station [25], and a focal length of 6.4 m, assumed for this study.

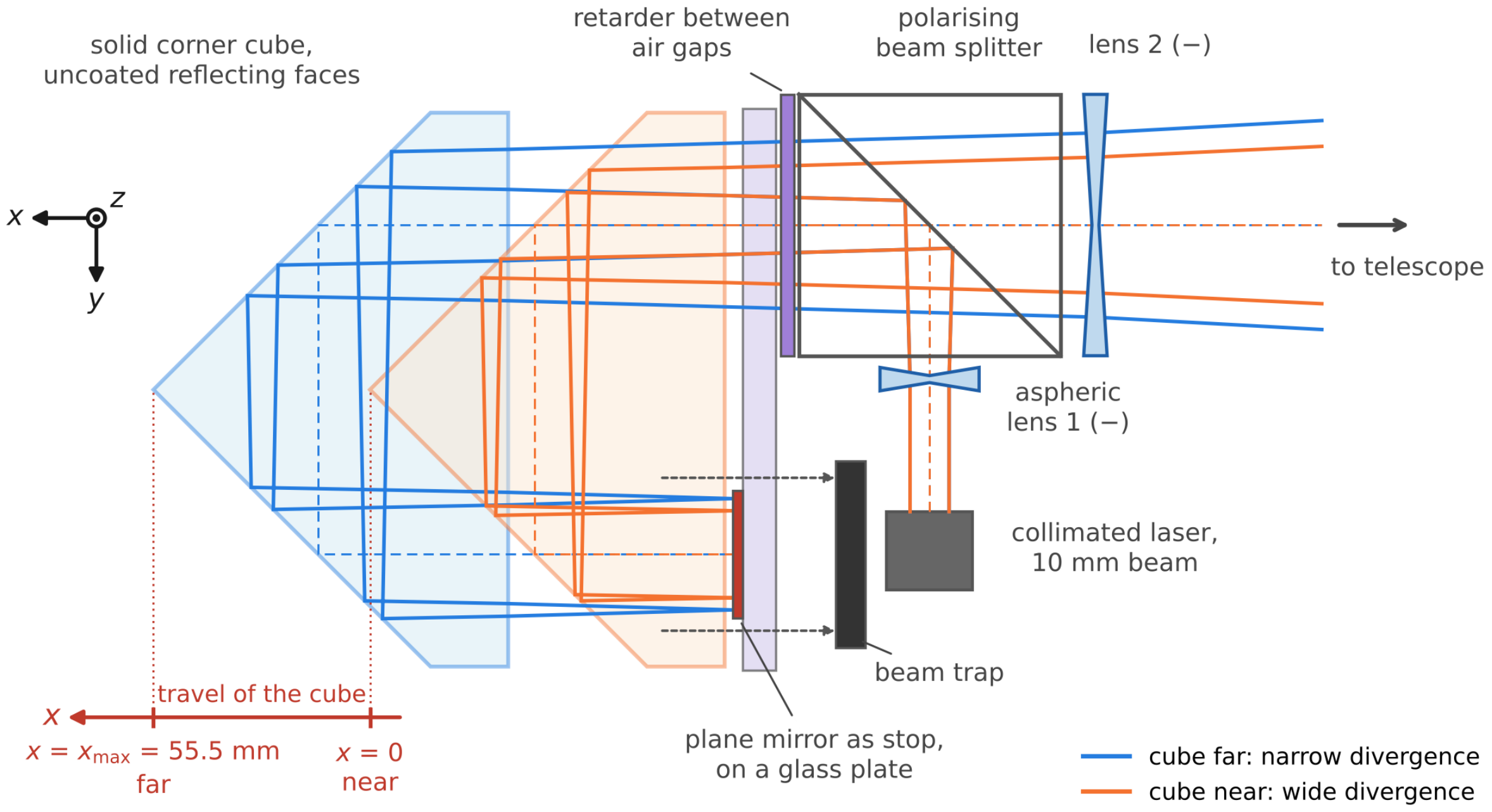

**Fig. 1.** Optical layout, seen from above, with the cube at both ends of its travel. The coordinate frame is used throughout the paper: $x$ is the direction in which the cube moves, $y$ lies in the plane of the drawing and $z$ points towards the reader. The flat drawing shows two of the three reflections in the cube. The plane mirror is the stop; the light beside it ends in the beam trap.

## 2.2 No internal focus

The beam expands from lens 1 to the telescope. The highest irradiance therefore occurs at the first lens, where a 10 mm beam has a peak of 2.5 $W/cm^2$ per watt of laser power. Folding the same path around a real focus would make the cube much smaller, but at the same convergence angle the peak irradiance at the focus would be higher by nearly five orders of magnitude. The larger cube, 138 mm wide in this design, is the price for avoiding it. Only weak reflections come to a focus: the 0.05 % reflected at the concave face of lens 1 converge 40 mm in front of this lens, where no part may stand, and the 0.05 % reflected at lens 2 converge in the folded path, at some positions of the cube on the plane mirror. Their peak irradiance is 1 $kW/cm^2$ to 2 $kW/cm^2$ per watt of laser power.

The reflecting faces of the cube need no coating. The angle of incidence inside the glass is 54.7°, well above the critical angle of 43.8° for fused silica, so that the six reflections cause neither coating loss nor coating absorption. Only the front face, which the beam crosses four times, has an anti-reflection coating; without it 12.6 % of the light would be lost. Figure 2 shows the arrangement in three dimensions. Beam splitter, retarder and mirror plate form one glass block, because the pointing depends on their relative angles. The beam splitter and the mirror plate are bonded to the same base plate of fused silica, the glass bench in Fig. 2, so that both angles have a common reference.

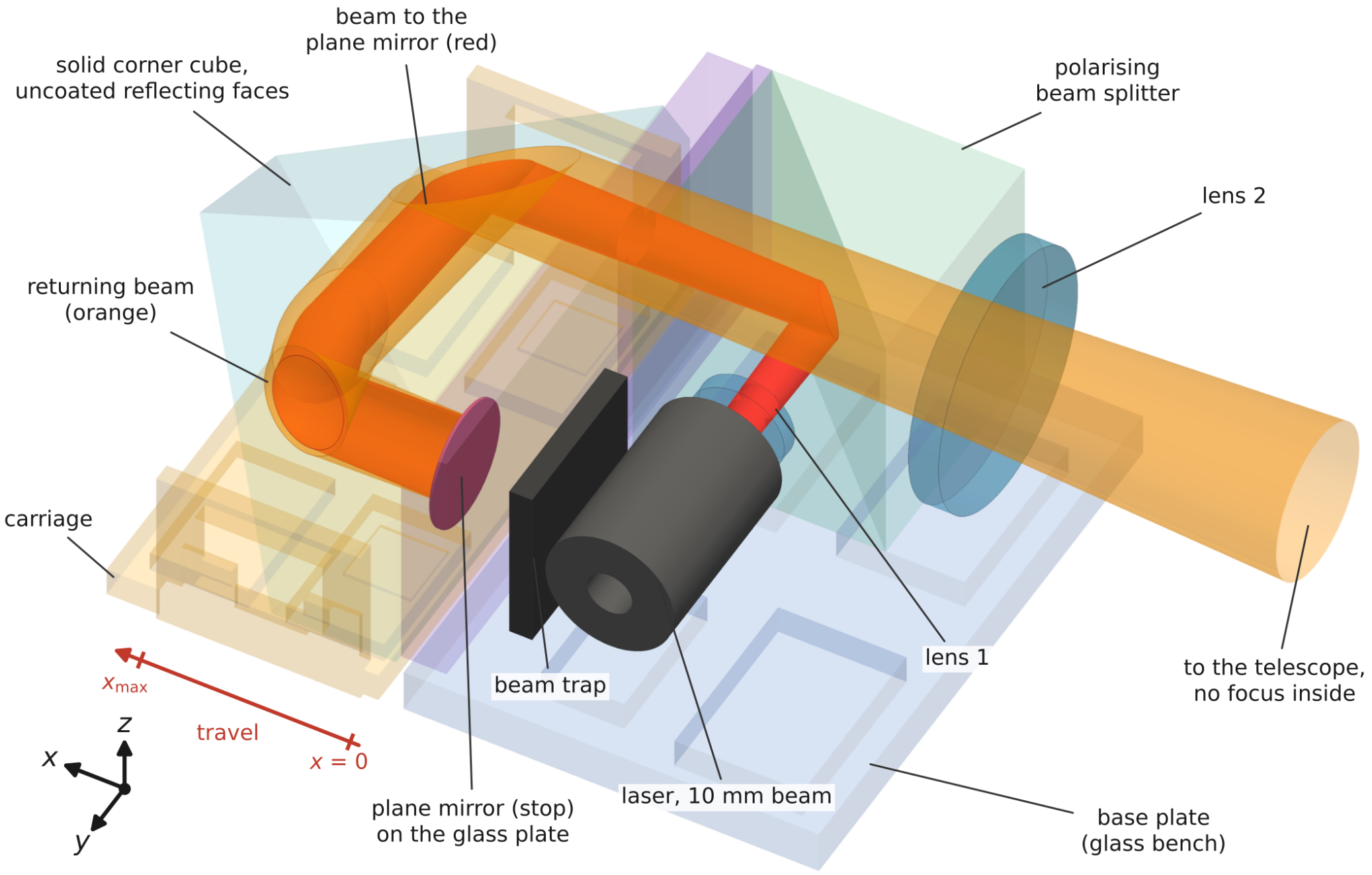

**Fig. 2.** Three-dimensional view with the coordinate frame of Fig. 1. The beam to the plane mirror is shown in red, the returning beam in orange. The beam trap takes the light that passes beside the plane mirror.

Established techniques exist for each joint of this block. The two prisms of the beam splitter are optically contacted, as in catalogue parts for high power [26]; the contact adds no absorbing layer. Hydroxide catalysis bonding joins fused silica with layers of 26 nm to 200 nm, keeps the parts aligned to better than a micrometre [27] and is used in optical benches for space interferometers [28]. Such a joint is transparent, but at 1550 nm it absorbs about 165 ppm when new and 55 ppm after a month [29]. For this reason it is intended for joints outside the beam only. Here it connects the beam splitter and the mirror plate to the base plate. Their angles are measured with a theodolite, and the angle in the plane of the base plate is corrected before the bond sets. With such bonds the direction of a reflected beam has been set to better than 10 µrad in this plane, where the part can be turned for about two minutes of time, before the bond sets. Perpendicular to it the polished lower face determines the angle: the largest of three measured beams was off by 54 µrad after six reflections [30]. For independent errors this corresponds to 22 µrad per reflection ($54\ \mu\mathrm{rad} / \sqrt{6}$), or to a tilt of the part itself by 11 µrad. A tilt of 25 µrad ($2\sigma$), which turns a reflected beam by 50 µrad, is therefore a realistic tolerance, but it remains to be shown for parts as large as these. The retarder consists of crystalline quartz, whose thermal expansion is more than ten times that of fused silica. It is therefore glued at its rim, outside the beam, with an air gap of 0.1 mm on each side; the four glass surfaces at these gaps have anti-reflection coatings. All calculations use this arrangement. Small tilts of this plane-parallel plate do not affect the pointing; the angles that matter are held by the base plate. A similar glass block was built for ATLID, the lidar of the EarthCARE satellite: its high-spectral-resolution etalon combines polarising beam splitters made of glued silica prisms, quarter-wave plates and an optically contacted etalon [31].

The lenses can be included as well. If both lenses have a flat outer zone, they can be bonded to the block through spacer rings of fused silica that keep the air gaps. Lenses, beam splitter, retarder and plane mirror then form one rigid unit, and the cube is the only separate part. Lens 1 is bonded last, after it has been aligned with the beam itself (Section 3.3). The bond has to hold it to about 1 µm, because each micrometre leaves 0.1 µrad over the travel (Section 4.3); bonds of this type have kept parts aligned to better than a micrometre [27].

## 2.3 Why the output direction does not depend on the cube

An ideal corner cube returns a beam antiparallel to its input for any orientation. A sideways shift $\delta$ of the cube (in mm, along $y$ or $z$) still displaces the beam by $2\delta$ in a single pass (Fig. 3a). In front of a lens, this displacement becomes a pointing error. In the double pass the plane mirror sends the beam back along the same line, and the second pass removes the displacement of the first (Fig. 3b). This property is known from interferometry [16] and from the patents cited above [19], [20]; here it is applied to the pointing of an uplink. The remaining sensitivity lies in the fixed parts, which can be joined to one rigid glass unit (Section 2.2).

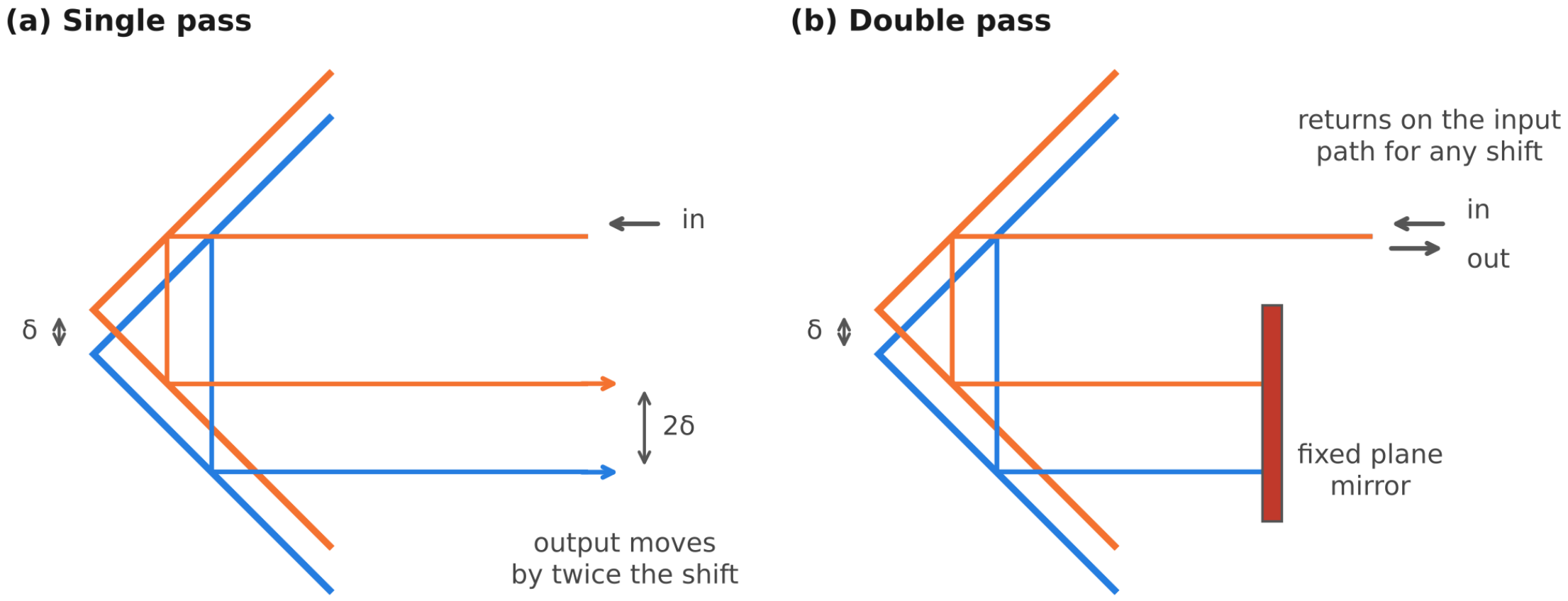

**Fig. 3.** Effect of a sideways shift $\delta$ of the cube. (a) Single pass: the output is displaced by $2\delta$. (b) Double pass: the output returns on the input path.

### 2.4 Polarisation

Input and output are separated using polarisation routing. The optical benches of the space interferometer LISA separate the transmitted from the received beam in the same way, with a polarising beam splitter [28], [32]. With ideal mirrors a quarter-wave plate would be sufficient. Total internal reflection, however, delays the two polarisation components differently, and an uncoated corner cube changes the polarisation state in a way that depends on the sector through which the beam enters [33], [34]. Coatings that compensate the phase have been proposed for interferometers [35]. We use a different property. On the way back the light meets the same faces in reverse order, so that the round trip through the cube acts as one linear retarder with a fixed axis. A single additional plate with suitable retardance and orientation, the retarder in Fig. 1, then turns the reflected polarisation completely into the transmitted one.

This holds for the light that enters through the same sector as the centre of the beam. The rim of the beam reaches beyond the two seams that limit this sector. There the light meets the faces in another order, for which the retarder is not designed. For this reason the plane mirror is the stop. It is just large enough for the light of the telescope pupil, and the light from beyond the seams passes beside it.

## 3. Methods

### 3.1 Ray tracing

The system was traced with a sequential, three-dimensional ray trace written for this work. It applies exact refraction and reflection at every surface, including each face of the cube in the order of incidence, and sums the optical path. The model runs from the collimated laser beam through both lenses, all glass surfaces and both passes of the cube to the telescope with its conic mirrors. The refractive index of fused silica is 1.4440. Five positions over the travel were evaluated. The wavefront error is the rms deviation in the exit pupil without piston, tilt and defocus, because tilt is reported separately as pointing and defocus is the quantity being controlled. It is taken over the telescope pupil, that is the aperture of 0.8 m without the central shadow of 0.28 m, with equal weight. Its radius is 1.18 to 1.39 times the $1/e^2$ beam radius. For the Strehl ratio the wavefront error was also weighted with the Gaussian intensity. The aspheric terms were optimised for the smallest wavefront error over the five positions.

The nominal system was checked with the open-source program Optiland (version 0.7.1) [36]. In addition, a second program was written independently from the lens data alone, with its own error maps. All three models agree within 0.05 nm rms in the nominal wavefront error. The second program also reproduces the sensitivities and the statistics of Section 4. An independent Optiland model of the folded path, entered from the lens data, gives the same sensitivities. Optiland also traced 200 random systems with the tolerances of Section 4.2, in which the error maps were applied as real deformations of the surfaces and the index was constant. The results differ from ours by less than 0.5 nm rms in the wavefront error and by less than 0.004 µrad in the direction. A further 48 systems of this kind, with their own random numbers, served to test the two-step alignment of Section 3.3. The polarisation was confirmed with a polarised ray trace in Optiland, for 13 nominal cases and for 20 random systems with stressed glass, and with the second program for ideal parts and for 200 random systems without stress. These checks verify the calculation, not the assumed errors.

### 3.2 Surface errors and tolerances

Every surface received its own random error map with a power spectral density falling as $f^{-2.6}$, where $f$ is the spatial frequency (in $mm^{-1}$), scaled to a given rms value over the clear aperture after removal of piston, tilt and focus. The clear aperture covers the full telescope pupil. Both passes use the same map of a cube face, so that errors add up where the footprints overlap. The rms value was assumed to be one fifth of the peak-to-valley specification at 633 nm. The grades in Table 1 are offered by manufacturers [37], [38], although not for a cube of this size. The grade of the asphere, 0.15 λ, is the best of the three grades offered in [37] (2 λ, 1 λ and 0.15 λ). The refractive index was given a smooth random variation over each block. Its assumed values, $1 \times 10^{-6}$ in the cube and $2 \times 10^{-6}$ in the glass block, are tighter than the data sheets ($3 \times 10^{-6}$ for Suprasil 311 and $4 \times 10^{-6}$ for Suprasil 3001 [39]), so that the glass has to be selected.

The tolerances were first varied one group at a time, in 1000 random systems per group, and then all together in 1000 random systems. They are listed with their effects in Table 1 (Section 4.2). The off-pointing caused by a single alignment error is proportional to this error; its 95 % values were therefore calculated from the sensitivities, in 200 000 random systems. The tilts of the beam splitter and of the plane mirror assume that both are aligned with a theodolite and bonded to the same base plate (Section 2.2). For the beam splitter only the reflecting layer is tilted. This is the cautious case, because a tilt of the whole prism has 1.44 times less effect. The position and the direction of the laser beam in front of lens 1 were varied as well. Values marked “2σ” are normally distributed and values marked “±” uniformly. The index variation is a peak-to-valley value. The motion errors of the cube were set much larger than those of a commercial guide on purpose and drawn anew at each position.

### 3.3 Pointing

Sensitivities were obtained by perturbing one element at a time and tracing the central ray to the sky. In the statistical analysis we evaluate the off-pointing, that is, the angle between the output direction and that of the perfect system. It includes the direction of the central ray and the wavefront tilt that surface and index errors add over the telescope pupil, weighted with the intensity. We state the angle that 95 % of the systems do not exceed.

Most of the off-pointing is systematic and can be corrected linearly. A tilted or displaced fixed part changes the angle of the beam by a constant amount. The resulting displacement grows in proportion to the path behind this part, and this path grows linearly with $x$. While the cube travels, the output direction $\mathbf{d}$ therefore moves along a straight line on the sky (Fig. 4a), and two measurements determine it:

$$\mathbf{d}_{\mathrm{c}}(x) = \mathbf{d}(0) + [\mathbf{d}(x_{\mathrm{max}}) - \mathbf{d}(0)] \, x / x_{\mathrm{max}} \tag{3}$$

Here $x$ is the position of the cube and $x_{\mathrm{max}}$ the full travel, both in mm and as marked in Fig. 1. The wide end lies at $x = 0$ and the narrow end at $x = x_{\mathrm{max}}$. The vector $\mathbf{d}(x)$ is the output direction on the sky at the position $x$, measured from the direction of the perfect system. It has two components in µrad, $d_{\mathrm{y}}$ in the plane of Fig. 1 and $d_{\mathrm{z}}$ perpendicular to it. $\mathbf{d}(0)$ and $\mathbf{d}(x_{\mathrm{max}})$ are the directions measured at the two ends of the travel, and $\mathbf{d}_{\mathrm{c}}(x)$ is the direction calculated from them, all in µrad.

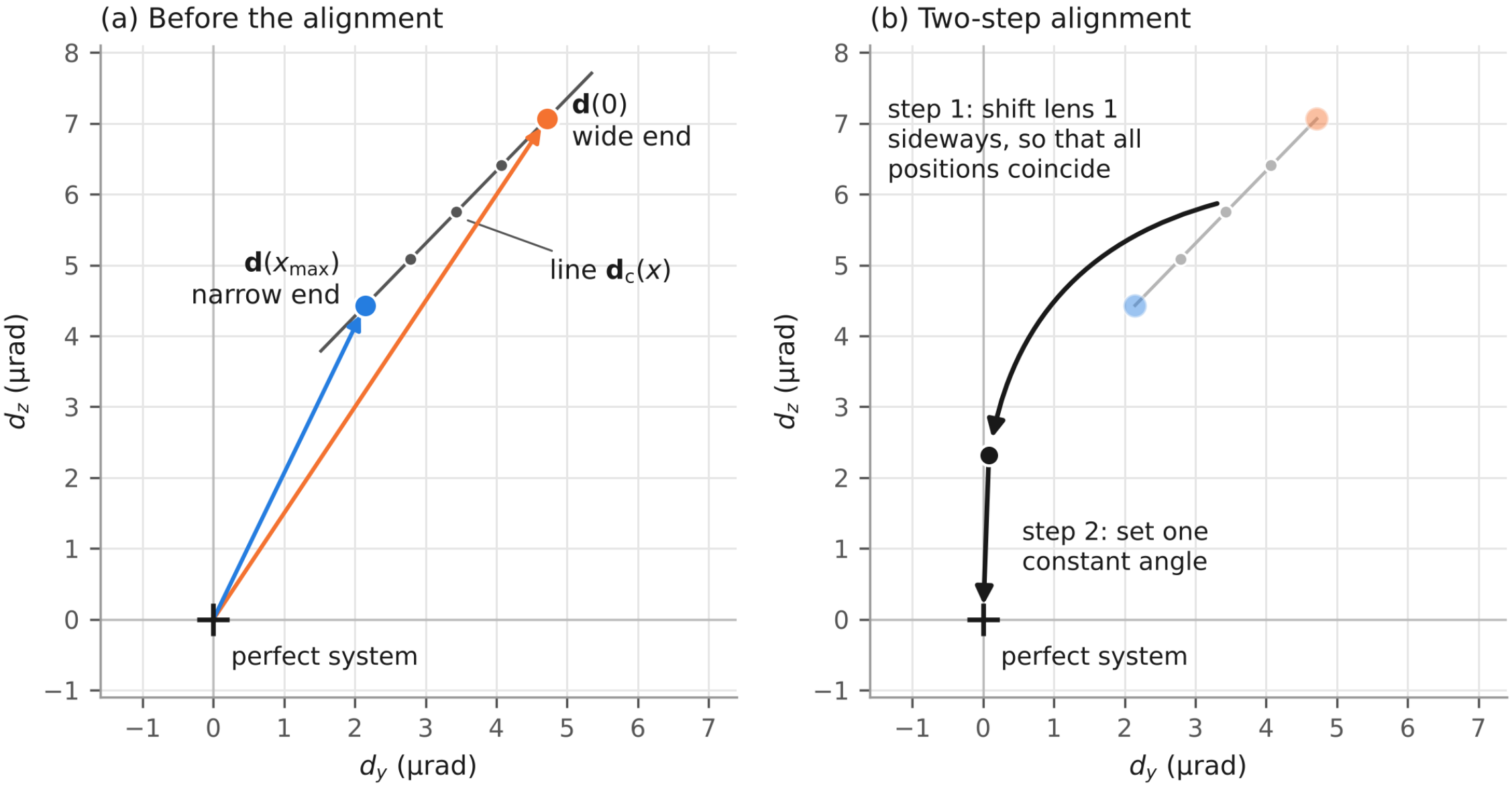

**Fig. 4.** Output direction on the sky for one of the random systems of Section 4.3. (a) Before the alignment: directions at five positions of the cube (dots) and the straight line of Eq. (3). The origin is the direction of the perfect system. (b) Two-step alignment of the same system: a sideways shift of lens 1 by 36 µm brings all positions to one point, and one constant angle brings this point to the origin.

A steering mirror applies $-\mathbf{d}_c$ as a function of the measured position $x$ of the cube. If each measurement has a random error with the standard deviation $\sigma$ per component (in µrad), the correction has the standard deviation $\sigma \sqrt{(1 - q)^2 + q^2}$ with $q = x / x_{max}$, that is $\sigma$ at both ends and $0.7\ \sigma$ in the middle of the travel. In 95 % of the cases its error stays below 2.45 times this value.

For the calibration the cube is moved to both ends of its travel and the output direction is measured there. In the laboratory this is done with an autocollimator or with a camera in the focus of a long lens. At a ground station, a part of the outgoing beam can be returned to the tracking camera and compared with the image of a star; a calibration with stars has determined the point-ahead angle of a transmitter to better than 0.2 µrad [24]. A third measurement in the middle of the travel checks the linearity. The calibration is repeated only when the fixed parts change, for example with temperature. The statistical analysis gives the remainder after this correction, evaluated at five positions.

The off-pointing can also be removed by alignment, because its slope and its constant part can be adjusted separately. We call this procedure the two-step alignment (Fig. 4b). Step 1 removes the slope: the cube is moved back and forth between $x = 0$ and $x_{max}$, and lens 1 or the laser beam is shifted sideways until the output direction no longer changes. The shift turns the beam in front of the cube and thereby cancels the slope. Step 2 removes the constant part: the remaining constant angle is set once, for example with the steering mirror. No correction is then needed during the travel, and the measurement at both ends serves only to detect drift. We applied the two-step alignment to 1000 random systems with all errors of Table 1. As on a real bench, the shift was derived only from the output directions at both ends and from the sensitivities of the perfect system, and it was repeated once.

### 3.4 Polarisation

The electric field was followed along every ray through both passes, with the exact Fresnel phases of total internal reflection at the local angle of incidence. The order of the cube faces was determined for every ray, and light that passes beside the plane mirror was removed. The polarisation directions at the beam splitter were calculated for each ray, because a divergent beam meets the coating at slightly different planes of incidence. The beam was weighted with its Gaussian profile up to 1.8 beam radii. The result is the share of the light that remains in the wrong polarisation and returns to the laser. Retardance and orientation of the plate were optimised for this share. The plate was treated as ideal, with the same retardance for every ray; the effect of a real plate is given in Section 4.4.

The effect of the assembly tolerances was analysed with 500 random systems for each of three glass qualities. The following quantities were varied: retardance of the plate ($\pm \lambda/300$), orientation of the plate (0.5°, or 0.1° if it is turned to the minimum), polarisation of the laser (1°), mounting of the cube (2 mrad roll, 1 mrad tilt) and motion of the cube (0.2 mrad); the angles are $2\sigma$ values. The beam splitter was assumed to reflect 99.8 % of the s-polarised and 1 % of the p-polarised light. Stress birefringence was modelled as a smooth random stress field in the cube and in the glass block. The birefringence was averaged through the part along three perpendicular directions, and the field was scaled so that the largest value within the central 80 % of the part equals the limit of the glass. The limits are 5 nm/cm, as specified for homogeneous fused silica such as Suprasil 311 [39], and 1 nm/cm for selected glass; the third quality is free of stress.

The light returned to the laser can be blocked in front of lens 1 by a Faraday isolator, that is, a Faraday rotator between two polarisers. Isolators for average powers of 1 kW and more have been demonstrated near 1.06 µm [40], [41]. Most of the terbium-based materials used there are not transparent above about 1.5 µm [41], so that an isolator for this power at 1550 nm probably needs another material and has to be tested.

### 3.5 Laser heating and losses

The heating of the glass was estimated for steady state with radial heat flow, using an absorption of 1 ppm/cm in the glass and of 10 ppm for each pass through a coated surface, for each of the two passes at the beam splitter layer and for the plane mirror. These values are assumptions: the data sheet of a low-hydroxyl fused silica gives 0.25 ppm/cm at 1064 nm and 1 ppm/cm at 1319 nm, but no value at 1550 nm [42]. Hydroxyl adds to this absorption. We estimate about 0.3 ppm/cm at 1550 nm for each ppm of hydroxyl from the wet-fibre values in Table I of [43]; the thermal silica in the same table sets an upper limit of about 3 ppm/cm. The transmission was added up from component values that are targets for a supplier, not catalogue values: 0.05 % loss per anti-reflection coating, 99 % transmission of the beam splitter and 99.8 % reflection.

## 4. Results

### 4.1 Divergence and nominal wavefront

Figure 5a shows the full divergence over the position $x$ of the cube. It falls linearly from 1.01 mrad in the near position to the diffraction limit in the far position, by 18 µrad per millimetre of travel. Apart from diffraction, the deviation from a straight line is below $5 \times 10^{-5}$ of the range. Diffraction is added as the root of the sum of squares, with the angle of the uncut Gaussian beam, which is 2.9 µrad in the far position. With the cut by the aperture and by the central shadow, the central lobe is 3.2 µrad wide. Diffraction adds more than 1 % to the divergence only within about 1 mm of the far position. The beam diameter on the primary mirror decreases by 15 % from the narrow to the wide setting. With perfect surfaces, the wavefront error over the pupil is 2 to 6 nm rms at all positions (Fig. 5b). The quality of the parts, not the design, therefore sets the wavefront error. These values do not include the diffraction at the edge of the plane mirror. It adds a fine ripple of 2 nm rms at the wide end and 13 nm rms at the narrow end. Since it adds to the other errors as the root of the sum of squares, it raises the 95 % value of Section 4.2 by at most 1 nm rms.

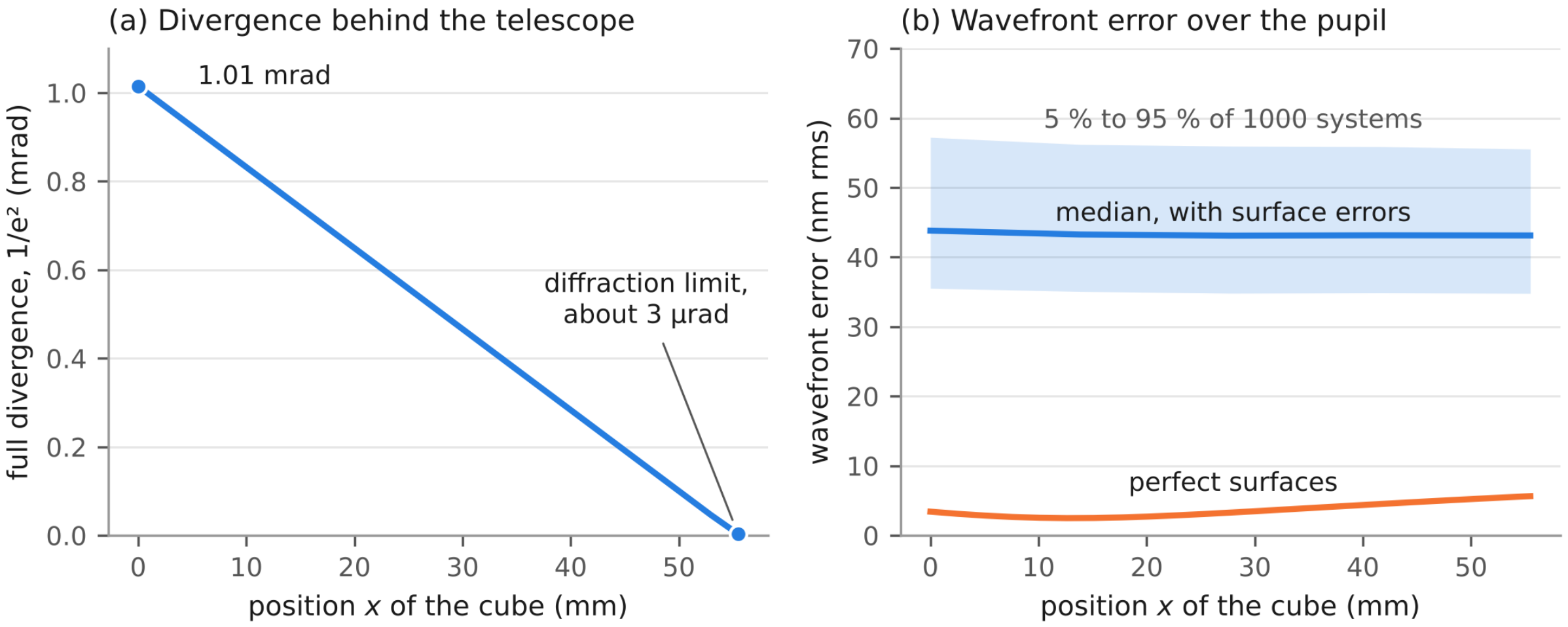

**Fig. 5.** (a) Calculated full divergence ($1/e^2$ width) behind the telescope, including diffraction. (b) Wavefront error over the telescope pupil, without piston, tilt and defocus.

## 4.2 Wavefront error and off-pointing with surface errors and tolerances

Table 1 lists the tolerances and the effect of each group alone.

With all groups together, the largest wavefront error over the travel has a median of 45 nm rms, stays below 57.5 nm rms in 95 % of the systems and reaches 77 nm rms in the worst of the 1000 cases (Fig. 6). The second program gives 45, 57.5 and 71 nm rms for another 1000 cases. Weighted with the intensity, the 95 % value is 54 nm rms, equivalent to a Strehl ratio of 0.95 in the Maréchal approximation. The error hardly changes over the travel. The alignment tolerances alone leave it at 7 nm rms. The surfaces dominate, and among them two groups. The faces of the cube are the largest surfaces and are used twice at nearly the same place, so that their errors add up. In the glass block of beam splitter, retarder and mirror plate the reflecting layer contributes most, 28 of the 36 nm rms, because a surface error acts on a reflection inside the glass almost five times as strongly as on a transmission.

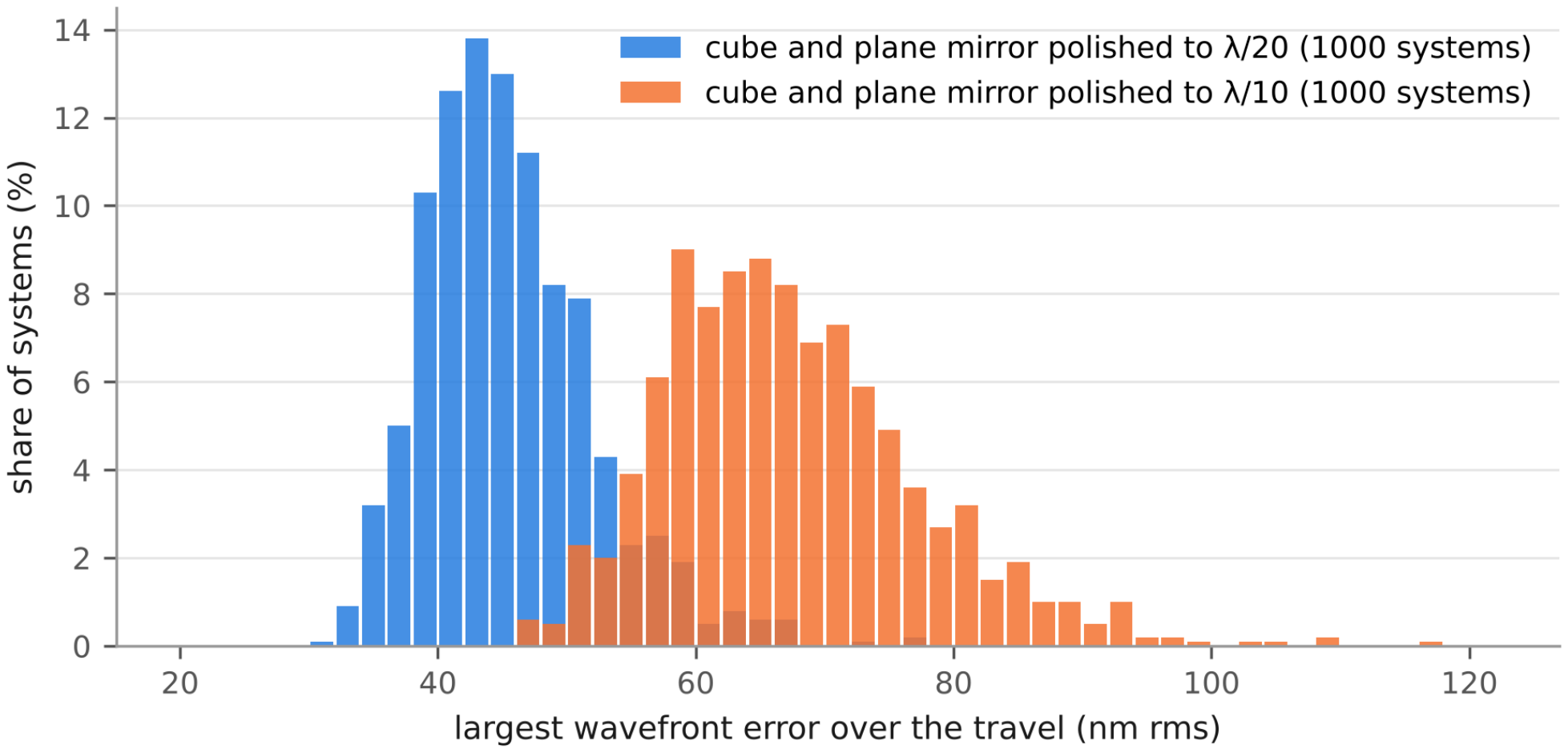

**Fig. 6.** Distribution of the largest wavefront error over the travel for two polishing grades of the cube and the plane mirror.

**Table 1.** Tolerances and their effect. Wavefront error: 95 % value of the largest error over the travel, including the 5.6 nm rms of the perfect system. Off-pointing: 95 % value at the wide / narrow end, before correction. Bold: the largest contributions at the wide end.

| Group | Tolerance | Wavefront error (nm rms) | Off-pointing (µrad) |
| --- | --- | ---: | ---: |
| *Surfaces (peak to valley at 633 nm) and glass* | | | |
| Cube faces | $\lambda/20$ | 32 | 0.2 / 0.1 |
| Cube front | $\lambda/20$ | 9 | < 0.1 |
| Plane mirror | $\lambda/20$ | 15 | < 0.1 |
| Beam splitter, retarder and mirror plate | $\lambda/10$ | 36 | 0.1 / 0.1 |
| Lens 1, both surfaces | $0.15\ \lambda$ | 15 | < 0.1 |
| Lens 2, both surfaces | $\lambda/10$ | 11 | < 0.1 |
| Index variation, cube / glass block | $1 \times 10^{-6}$ / $2 \times 10^{-6}$ | 17 | 0.2 / 0.3 |
| *Alignment of the fixed parts* | | | |
| **Lens 1, sideways** | 25 µm ($2\sigma$) | 6 | **5.7 / 2.5** |
| Lens 1, tilt | 1000 µrad ($2\sigma$) | 6 | 0.1 / 0.1 |
| Lens 2, sideways | 50 µm ($2\sigma$) | 6 | 4.5 / 4.5 |
| Lens 2, tilt | 1000 µrad ($2\sigma$) | 7 | 0.5 / 0.5 |
| Lens radii; aspheric terms; axial positions | ± 0.1 %; ± 0.5 %; ± 100 µm | 6 | < 0.1 |
| Beam splitter (reflecting layer), tilt | 25 µrad ($2\sigma$) | 6 | 2.8 / 1.4 |
| Plane mirror, tilt | 25 µrad ($2\sigma$) | 6 | 3.0 / 2.5 |
| **Angles of the cube faces** | 10 µrad ($2\sigma$) | 6 | **4.9 / 4.0** |
| **Laser beam, sideways** | 50 µm ($2\sigma$) | 6 | **6.3 / < 0.1** |
| Laser beam, direction | 100 µrad ($2\sigma$) | 6 | 4.4 / 1.8 |
| *Motion of the cube* | | | |
| Sideways, along $y$ and $z$ | 100 µm ($2\sigma$) | 6 | < 0.0001 |
| Tilt about $x$, $y$ and $z$ | 200 µrad ($2\sigma$) | 6 | < 0.0001 |
| *All groups together* | | | |
| As listed | | 57.5 | 12.3 / 7.6 |
| Cube and plane mirror only $\lambda/10$ | | 85 | 12.3 / 7.6 |

The polish of the cube and the reflecting layer of the beam splitter are therefore the critical specifications for the wavefront. If the cube and the plane mirror reach only $\lambda/10$, the median rises to 66 nm rms and the 95 % value to 85 nm rms. If the cube, the plane mirror and the whole glass block reach $\lambda/20$, the 95 % value falls to 46 nm rms. A grade of $\lambda/20$ over 138 mm is a custom order that likely requires advanced processes or long polishing durations. A larger index variation of the glass has a smaller effect. With $3 \times 10^{-6}$ in the cube and in the glass block, the limit in the data sheet of a homogeneous grade [39], the 95 % value rises only from 57.5 to 58.5 nm rms; with $2 \times 10^{-6}$ in the cube and $4 \times 10^{-6}$ in the glass block it reaches 62 nm rms. The air gaps at the retarder add four surfaces that the beam crosses twice. With the retarder in contact on both sides the median would be 42 nm rms and the 95 % value 53 nm rms.

The off-pointing is caused almost entirely by the alignment; surface and index errors contribute only about 0.3 µrad. No single part dominates. At the wide end the largest contributions come from the sideways positions of the laser beam and of lens 1, followed by the angles of the cube faces. The beam splitter and the plane mirror, which are bonded to a common base plate, contribute less. The motion of the cube is not critical: even with real surfaces, it changes the direction by less than 0.006 µrad in 200 random systems. With all groups together, 95 % of the systems stay below 13 µrad at the wide end and 8 µrad at the narrow end. For comparison: with tilts of 100 µrad and a centring of lens 1 to 50 µm, the values would be 22 µrad and 14 µrad.

This off-pointing does not have to be removed inside the mechanism. An uplink needs a steering mirror for the point-ahead angle in any case; such mirrors have been demonstrated at a ground station [24] and are planned for LISA [32]. For a satellite in low Earth orbit the point-ahead angle reaches 53 µrad [24]. If the range of the mirror is about 13 µrad larger, it also compensates the off-pointing by following the line of Eq. (3) while the cube moves.

### 4.3 Pointing

Table 2 lists the sensitivities. Neither a sideways shift of the cube by 100 µm nor a tilt by 1000 µrad changes the output direction within the numerical resolution. In a single pass, a shift of only 1 µm would already move the beam by 0.16 µrad on the sky.

Constant errors of the fixed parts make the output direction walk along a straight line while the cube moves. For the tolerances of Table 1 this walk is 3.7 µrad in the median and 7.6 µrad in the 95 % case. The constant part is larger, 4.5 µrad and 9.5 µrad in the middle of the travel. After the linear correction of Eq. (3) less than 0.01 µrad remains in all 1000 systems, although the cube shifts and tilts at random by the amounts of Table 1. The second program confirms these values.

The two-step alignment described at the end of Section 3.3 leads to the same result without a correction during the travel. In step 1, lens 1 is shifted sideways until the output direction no longer changes with $x$; in step 2, one constant angle is set. If step 1 is left out and only the constant angle is set in the middle of the travel, up to about 4 µrad remain at its ends in 95 % of the systems. With step 1 less than 0.01 µrad remains. In 95 % of the systems the shift of lens 1 that this needs stays below 75 µm (first program) or 80 µm (Optiland). The setting of lens 1 then decides: each micrometre of error leaves 0.1 µrad over the full travel. The wavefront error changes by less than 0.6 nm rms. Optiland gives a similar result for 1000 systems with alignment errors and for 48 systems with deformed surfaces. A later drift is not covered. According to Table 2, for example, a tilt of the plane mirror by 1 µrad shifts the beam by up to 0.1 µrad.

**Table 2.** Calculated change of the direction on the sky for one perturbation at a time. If the effect differs between two axes, the larger value is given.

| Perturbation | Wide end (µrad) | Narrow end (µrad) |
| --- | ---: | ---: |
| Cube, 100 µm sideways | < 0.0001 | < 0.0001 |
| Cube, 1000 µrad tilt about any axis | < 0.0001 | < 0.0001 |
| *For comparison: cube in single pass, 1 µm sideways* | *0.16* | *0.16* |
| Plane mirror, 1 µrad tilt | 0.099 | 0.080 |
| Beam splitter (reflecting layer), 1 µrad tilt, plane mirror fixed | 0.103 | 0.050 |
| Lens 1, 1 µm sideways | 0.184 | 0.082 |
| Lens 2, 1 µm sideways | 0.074 | 0.074 |
| Laser beam, 1 µm sideways | 0.102 | < 0.001 |
| Laser beam, 1 µrad tilt | 0.036 | 0.015 |
| One cube face, 10 µrad angle error (largest value) | 2.9 | 2.3 |

The limit of the concept is that the double pass cancels the motion of the cube as a rigid body, but not a change of its shape. An angle error of a cube face enters with up to 0.3 µrad per µrad. Its constant part is removed by calibration, a drift is not. A monolithic cube is therefore preferable; for hollow retroreflectors the stability of the dihedral angles is known to be critical [44].

## 4.4 Polarisation

The beam enters the cube in the middle of one of its six sectors. The polarisation of the laser is perpendicular to the projection of the nearest cube edge, and the fast axis of the plate lies at 59.6° to this projection. This requires the beam splitter, lens 1 and the laser to be turned by 30° about the axis of the beam in front of the cube, which Figs. 1 and 2 do not show. For ideal parts at the design wavelength, a plate with a retardance of 23.6° per pass then reduces the light returned to the laser in the wrong polarisation to about $10^{-6}$ (Fig. 7a). Without any plate 12 % would return, and with an ordinary quarter-wave plate at 45° as much as 87 %. The tolerance is generous (Fig. 7b): an error of 1° in retardance or in orientation returns $2 \times 10^{-4}$ or $6 \times 10^{-5}$ of the light. Between 1540 nm and 1565 nm the calculated value stays below $2 \times 10^{-5}$ with a zero-order plate. In practice the plate consists of two crossed quartz plates (compound zero-order plate), and its retardance changes slightly with the angle of incidence. This adds about $2 \times 10^{-5}$ if each quartz plate is 1 mm thick and $7 \times 10^{-5}$ if each is 2 mm thick, also to the values of Table 3. The quartz plates should therefore be as thin as their polish allows. Rotations of the cube have an effect as well, because they change the orientation and the angles of incidence of its faces. A roll or a tilt of 1° returns up to $1.3 \times 10^{-3}$. The effect grows with the square of the angle and stays below $10^{-5}$ for the errors of common guides, which are well below 1 mrad. In practice, stress birefringence of the glass and the beam splitter set the limit, not the plate.

The stop is essential for these values. In the narrow setting the seams lie 1.23 beam radii from the centre of the beam, and a Gaussian beam has 0.7 % of its power beyond each of the two. Without the stop, $8 \times 10^{-3}$ of the light would return in this setting even with ideal parts. The light for the telescope pupil fills the plane mirror up to a radius of 16.1 mm, and the first light from beyond a seam arrives at 16.4 mm, so that a diameter of 32.6 mm separates the two. A sideways shift of the cube by 0.1 mm changes nothing, a shift by 0.2 mm returns $4 \times 10^{-5}$.

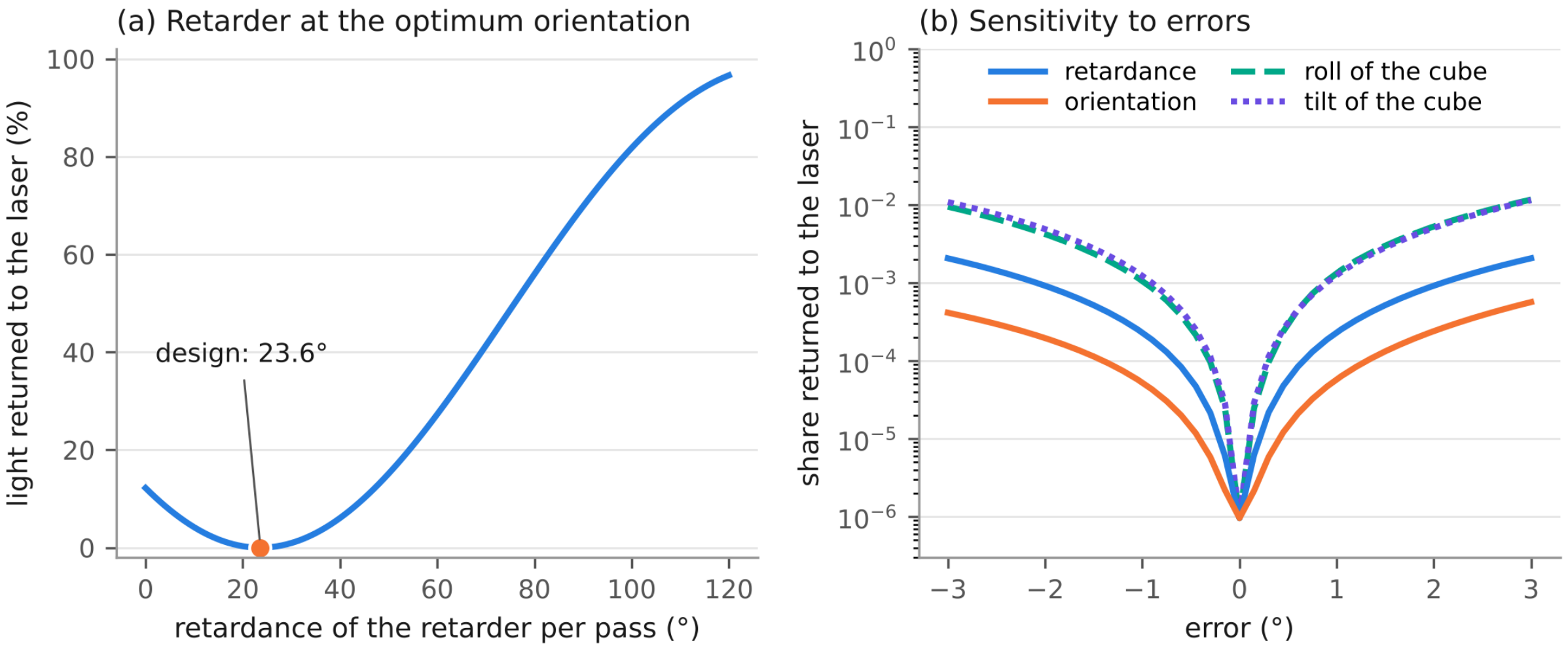

**Fig. 7.** Light returned to the laser in the wrong polarisation, largest value of three cube positions. (a) Dependence on the retardance of the plate. (b) Effect of errors of the plate and of rotations of the cube around the optimum; for the tilt the most sensitive direction is shown. Ideal parts, glass without stress, plane mirror as stop.

Table 3 gives the result of the random analysis. In glass without stress, 95 % of the systems stay below $3.2 \times 10^{-4}$, or below $7.4 \times 10^{-5}$ if the plate is turned to the minimum before it is fixed. In real glass the stress dominates. With 5 nm/cm, 95 % of the systems stay below 5 % of the light, which is too much at high power. With 1 nm/cm this value falls to $2.6 \times 10^{-3}$, and to $10^{-3}$ after turning the plate. If the birefringence of the finished parts is measured first and the retardance of the plate is matched to it, 95 % of the systems stay below $1.3 \times 10^{-4}$ with 1 nm/cm and below $1.1 \times 10^{-3}$ with 5 nm/cm. We therefore recommend selected glass with about 1 nm/cm, a plate that is turned to the minimum before it is fixed, and if possible a matched retardance. The wavefront is hardly affected: even with 5 nm/cm the stress adds less than 1 nm rms in 95 % of the systems, because the two passes have orthogonal polarisations and the first-order phase errors of the birefringence cancel: a phase difference $\delta$ shifts one polarisation by $+\delta/2$ and the other by $-\delta/2$. The mean index change of the same stress does not cancel and is counted as index variation.

**Table 3.** Share of the light returned to the laser in the wrong polarisation, with random tolerances: 95 % value (median). 500 systems per glass quality, largest value of three cube positions. For comparison: ideal parts return $10^{-6}$, or $2 \times 10^{-6}$ if the beam splitter reflects 1 % of the p-polarised light.

| Stress birefringence | Plate as calculated | Plate turned to the minimum | Retardance matched to the measured birefringence, plate turned to the minimum | Half-wave and quarter-wave plate, both at their best angles |
| --- | --- | --- | --- | --- |
| None | $3.2 \times 10^{-4}$ ($9.3 \times 10^{-5}$) | $7.4 \times 10^{-5}$ ($1.6 \times 10^{-5}$) | $5.2 \times 10^{-5}$ ($1.6 \times 10^{-5}$) | $2.5 \times 10^{-6}$ ($2.0 \times 10^{-6}$) |
| 1 nm/cm | $2.6 \times 10^{-3}$ ($6.9 \times 10^{-4}$) | $9.7 \times 10^{-4}$ ($1.5 \times 10^{-4}$) | $1.3 \times 10^{-4}$ ($3.7 \times 10^{-5}$) | $4.2 \times 10^{-5}$ ($1.8 \times 10^{-5}$) |
| 5 nm/cm | $4.8 \times 10^{-2}$ ($1.5 \times 10^{-2}$) | $2.5 \times 10^{-2}$ ($2.6 \times 10^{-3}$) | $1.1 \times 10^{-3}$ ($4.8 \times 10^{-4}$) | $1.1 \times 10^{-3}$ ($4.5 \times 10^{-4}$) |

The beam splitter adds a second contribution. With 99 % transmission, up to 1 % of the wanted light is reflected back towards the laser, whatever the retarder does. This light is polarised at right angles to the laser, so that a polariser in front of lens 1 removes it. The light of Table 3 has the polarisation of the laser and can only be blocked by the Faraday isolator of Section 3.4.

Weak reflections at coated faces are a third contribution, and they are not contained in Table 3. Seven faces lie at right angles to the beam before it enters the cube: two of the beam splitter, two of the retarder, two of the mirror plate and the front of the cube. With 0.05 % each, they return together about $3 \times 10^{-3}$ of the light towards the laser, in its own polarisation and as a diverging beam. This is more than the $10^{-3}$ of Table 3. The isolator has to block this light as well, and a value far below $10^{-3}$ in Table 3 only helps together with better anti-reflection coatings.

A half-wave and a quarter-wave plate in series give the same suppression if both are rotated to the right angles, because the pair can prepare any polarisation state in front of the cube. This is useful in the laboratory: no special retardance has to be ordered, and errors of the cube can be compensated in place. The last column of Table 3 gives the result.

## 4.5 Laser power and transmission

The beam travels through 54 cm of glass, which limits the usable power. With the assumed absorption, 28 mW are absorbed per 100 W of laser power, about four fifths of it in the coatings. The resulting thermal lens, fitted within the $1/e^2$ beam radius, changes the divergence by 0.27 µrad per 100 W. This change is proportional to the power and can be corrected with the position of the cube. If it is predicted to 10 %, 0.027 µrad per 100 W remain. Without laser heating, the setting of the divergence is uncertain by about 0.06 µrad, dominated by a position accuracy of ± 3 µm. The remaining thermal error exceeds this value above about 230 W. At higher power the accuracy of the divergence is therefore limited by the knowledge of the absorption, which must first be measured at 1550 nm. The part of the thermal aberration that cannot be removed by focusing is small: about 1 nm rms per 100 W for low-hydroxyl glass and radial heat flow. A hollow cube would avoid most of the glass, but would need coated mirrors and would be larger.

The choice of the glass is therefore important. Suprasil 311 is homogeneous and has a stress birefringence of at most 5 nm/cm, but it contains about 200 ppm of hydroxyl [39]. With the estimate of Section 3.5 it would absorb about 60 ppm/cm, so that the absorbed power and the thermal lens would be about 12 times larger: 3 µrad per 100 W, and an aberration of about 12 nm rms per 100 W that focusing cannot remove. Such a glass suits low power. For high power a glass with at most 1 ppm of hydroxyl is needed, for example Suprasil 3001 [39], selected for low stress. With 1 ppm of hydroxyl the limit of 230 W falls to about 210 W with our estimate and to about 140 W with its upper limit. For the same reason no bond should lie in the beam: five passes through hydroxide catalysis bonds of 55 ppm each would double the absorbed power.

The calculated loss is 2.4 % (0.10 dB) for the light within the pupil of the telescope. The beam splitter in transmission causes 1.0 %, the 20 passes through coated surfaces another 1.0 %, eight of them at the air gaps of the retarder, and the two coated reflections 0.4 %.

Beside the plane mirror pass 0.9 % of the beam in the wide and 5.8 % in the narrow setting. This is no additional loss, because this light would miss the telescope pupil in any case; in the narrow setting 6 % of the beam lies outside the pupil. At 1 kW, however, it carries up to 58 W, which the beam trap has to absorb without heating the glass block.

# 5. Future steps

## 5.1 Scaled laboratory set-up

The next step is a test at a scale of about 1:3 and at low power. To work without a telescope, the two lenses are changed so that they form an afocal beam expander of the Galilean type (Fig. 8). Lens 1 remains negative, lens 2 becomes positive. The output is collimated when the air-equivalent distance between the lenses equals the sum of their focal lengths. Moving the cube along $x$ changes this distance by four times the displacement and makes the output diverge or converge. The output can be measured directly.

The set-up represents the folded path, the uncoated cube, the separation by polarisation and the insensitivity to the motion of the cube. It does not represent the following properties of the full design. Both lenses are spherical, because the aberration of the smaller beam is below 1 nm rms without an asphere; the correction by lens 1 is therefore not tested. The cube is a catalogue part of 50.8 mm, so that the polish of a large cube is not verified. The divergence covers a factor of about 54, compared with about 350 in the full design, and laser heating is not tested.

Table 4 lists the parts, all from catalogues. The ray trace of Section 3 was repeated with the lens radii and thicknesses of these parts at 1550 nm, where the focal lengths are −103 mm and +466 mm. The expansion is 4.5. The output is collimated at $x = 32.5$ mm, with a beam diameter of 13.4 mm. Towards the near position ($x = 0$) the full far-field angle grows linearly to 8.0 mrad, from 0.15 mrad at the diffraction limit (Fig. 9). The stage has 50 mm of travel, so that the converging side can be tested as well. The smallest aperture is that of the wave plates, at 1.45 beam radii; the seams of the cube begin at 1.5 beam radii.

At catalogue prices of December 2026 the set-up costs about 15 000 EUR without tax and delivery: 2 400 EUR for the fibre-coupled laser with cable and collimator, 3 300 EUR for the optics, 8 600 EUR for the motorised stage with its controller, and 900 EUR for mounts and for a manual stage that shifts the cube sideways on purpose. The base plate, the posts, a machined holder for K1 and the measuring instruments of Section 5.2 are not included. As the pointing does not depend on the guide, a simpler motorised stage would be sufficient for most tests and would reduce the sum to about 8 600 EUR. The wavelength of the laser has to be checked on delivery, because the beam splitter is specified only up to 1550 nm.

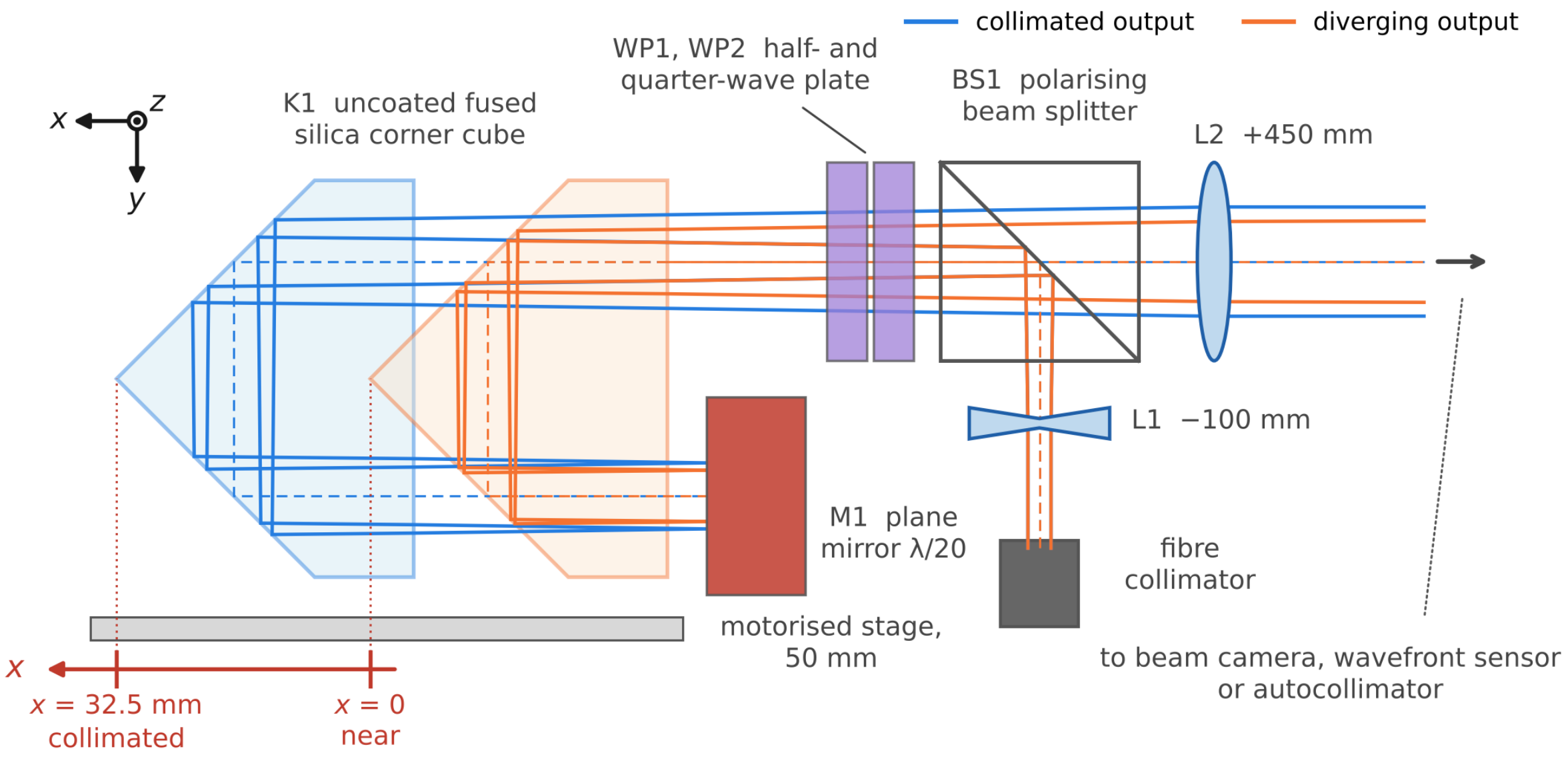

**Fig. 8.** Proposed laboratory set-up with catalogue parts, seen from above, with the cube at both ends of the diverging range. The coordinate frame is that of Fig. 1. The focal lengths are nominal values; at 1550 nm they are −103 mm (L1) and +466 mm (L2).

The uncoated front of the cube reflects 3.3 % of the light at each passage. This reflection would travel along the main beam and disturb the wavefront measurement. The concept offers a simple remedy: the cube is tilted by 10 mrad. The reflection then leaves the beam at 20 mrad, while the calculated direction of the main beam does not change and its wavefront error changes by less than 0.1 nm. The wave plates have to be set after the tilt, since the tilt alone would return up to $4 \times 10^{-4}$ of the light. With the catalogue data and typical values for the lens and plate coatings, a transmission of about 78 % is expected.

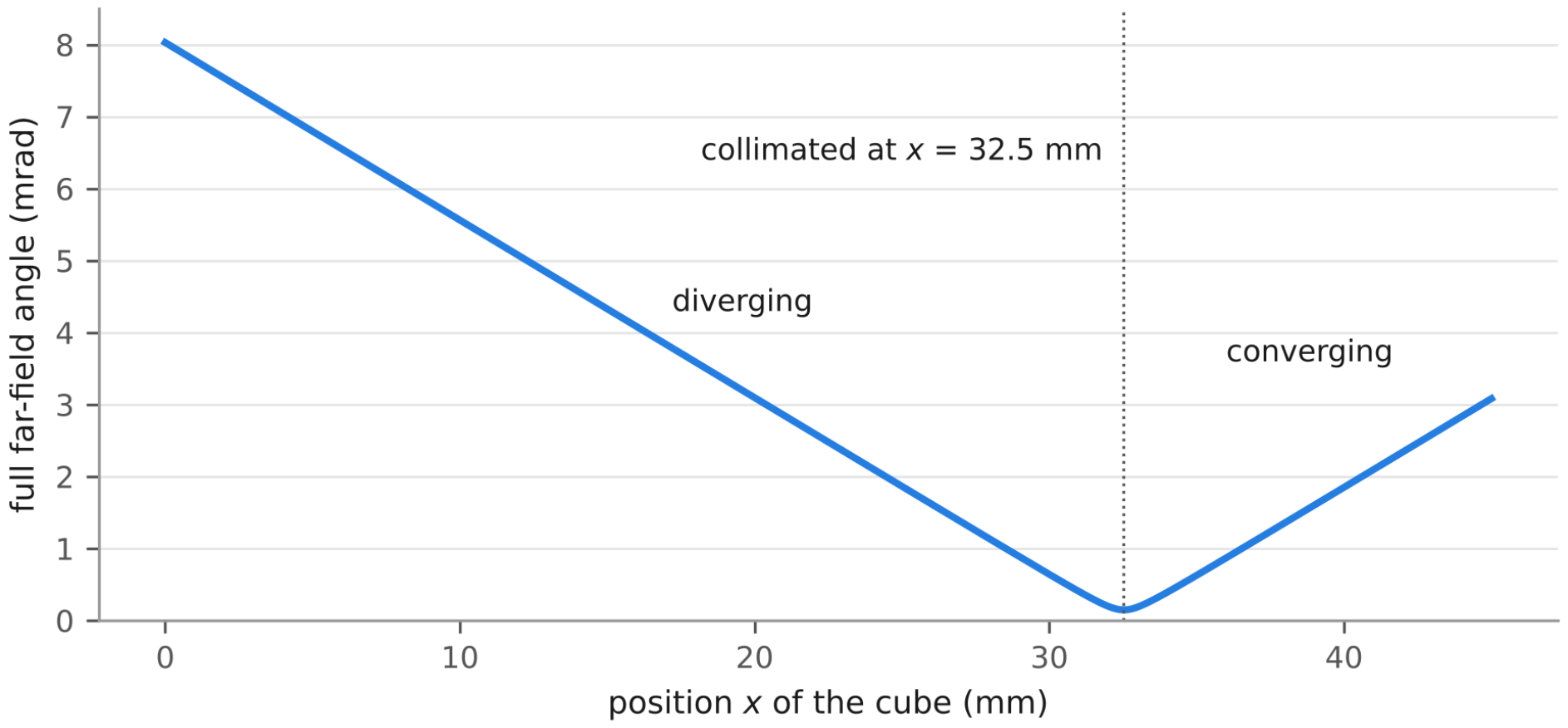

**Fig. 9.** Calculated full far-field angle of the laboratory set-up over the position $x$ of the cube, including diffraction.

**Table 4.** Main parts of the laboratory set-up.

| Part | Type | Relevant data |
| --- | --- | --- |
| Laser | Thorlabs S1FC1550PM [45] | 1550 nm, 1.5 mW, polarisation-maintaining single-mode fibre |
| Collimator | Thorlabs F260FC-1550 [46] | f = 15.6 mm; 3.0 mm beam (calculated) |
| L1 | Thorlabs LC1120-C [47] | −100 mm (−103 mm at 1550 nm), N-BK7, 25.4 mm |
| L2 | Newport KPX117AR.18 [48] | +450 mm (+466 mm at 1550 nm), N-BK7, 25.4 mm |
| BS1 | Edmund Optics 71-030 [26] | 25.4 mm, extinction 1000:1, 1520 nm to 1550 nm |
| WP1, WP2 | Edmund Optics 39-181, 39-180 [49], [50] | $\lambda/2$ and $\lambda/4$, zero order, aperture 18 mm |
| K1 | Edmund Optics 49-011 [51] | 50.8 mm, uncoated, 3 arcsec beam deviation |
| M1 | Edmund Optics 43-408-566 [52] | 25.4 mm, $\lambda/20$, protected gold |
| Stage | Newport ILS50CC with controller ESP302-1N [53], [54] | 50 mm travel, pitch and yaw ± 25 µrad |

## 5.2 Proposed tests

Table 5 lists the tests and the predictions.

**Table 5.** Proposed laboratory tests.

| Test | Method | Prediction |
| --- | --- | --- |
| Pointing against cube motion | Shift the cube sideways (along $y$ and $z$) by ± 0.5 mm and tilt it by up to 10 mrad; read the output direction with an autocollimator or a camera in the focus of a long lens | No change. In a single pass, 0.5 mm would give 2.1 mrad |
| Pointing over the travel | Measure the direction at several positions, correct with two points (Eq. (3)); then apply the two-step alignment of Section 3.3, in which a tilt of the collimator about a point 40 mm in front of lens 1 replaces the shift of lens 1 | Straight line with a walk of up to 0.9 mrad (95 %), which a tilt of up to 2.2 mrad removes; remainder limited by the stability of the fixed parts |
| Check of the sensitivity | Tilt mirror M1 by a known angle | 1.5 µrad per µrad (near), 1.2 (collimated) |
| Divergence | Beam diameter in the focus of a long lens or at several distances | Linear, 0.25 mrad per mm of cube travel |
| Polarisation | Rotate WP1 and WP2 to the minimum of the returned light, measured behind an analyser parallel to the laser polarisation; the light reflected by BS1 is polarised at right angles to it | Below $10^{-4}$ for angles set to 0.1° and glass with low stress; in practice limited by BS1 and the analyser |
| Light beyond the seams | In the collimated position, shift the cube sideways by up to 4 mm towards the beam with the manual stage; measure the returned light as in the line above, with WP1 and WP2 unchanged | Rise from below $10^{-4}$ to about $2 \times 10^{-3}$ at 2 mm, $6 \times 10^{-3}$ at 3 mm and $10^{-2}$ at 4 mm |
| Wavefront | Wavefront sensor or interferometer at 1550 nm over the travel, within the $1/e^2$ radius | About 75 nm rms (median) and 95 nm rms (95 %) with catalogue surface quality |
| Drift | Record direction and temperature over several hours | Explained by the temperature of the fixed parts |

The wavefront error is larger than in the full design because of the catalogue quality of the parts. Each part should be measured beforehand, so that the prediction can be made for the real parts. The first two tests are the most important ones, because they verify the property on which the concept relies.

### 5.3 Steps towards the application

Three tasks remain after the laboratory test. First, the losses of low-hydroxyl fused silica, of the coatings and of the joints must be measured at 1550 nm. Cavity ring-down is suited to this, because it resolves losses of a few ppm [55]. It yields the sum of absorption and scatter; the absorption alone, which causes the heating, follows from an additional photothermal measurement. Damage tests of samples at the intended irradiance follow. This work does not need the laboratory set-up and can start in parallel with it. Second, a large cube with $\lambda/20$ faces and low stress birefringence and the aspheric lens 1 must be procured and measured in transmission. The stress birefringence of the cube is measured before the retarder is ordered, so that its retardance can be matched. Third, the glass block, the cube and the beam trap need a detailed structural and thermal design with a coupled thermo-optical analysis, and the bonding to the base plate has to be tried with parts of the real size. The final step is a test at a ground station, in which the divergence is changed during a satellite link and the received power shows whether the pointing is kept.

## 6. Conclusion

We have presented a mechanism that changes the divergence of a high-power uplink by moving a single corner cube with uncoated reflecting faces between two fixed lenses, one of them aspheric. With 55.5 mm of travel and without an internal focus, the design covers the range from the diffraction limit, about 3 µrad, to a full divergence of 1 mrad. In the calculation, sideways motion and tilt of the cube do not steer the beam. The wavefront error over the telescope pupil stays below about 58 nm rms in 95 % of the simulated cases, and one retarder, designed for the phase shifts of the cube, reduces the light that returns to the laser in the wrong polarisation to about $10^{-3}$ or less if the glass has low stress. If the beam splitter and the plane mirror are bonded to a common base plate, assembly tolerances shift the output direction by less than about 13 µrad in 95 % of the cases. This shift changes linearly with the travel. It can be removed by the two-step alignment of Section 3.3, a sideways shift of lens 1 followed by one constant angle, or the steering mirror for the point-ahead angle can compensate it. An optical ground station could thus use one laser and one aperture for acquisition and communication and adapt the divergence during the link, without the precision of the guide setting the pointing error.

The analysis taught us three lessons. First, the double pass moves the demands from the guide to the fixed optics and to the shape of the cube: their stability sets the pointing, and the polish of the cube faces and of the beam splitter dominates the wavefront error once a single asphere has corrected the lenses. Second, the phase shifts of total internal reflection must be part of the design from the start, since an ordinary quarter-wave plate would return most of the light to the laser, and the light beyond the seams of the cube faces must be stopped; the stress birefringence of the glass then sets the limit. Third, the absorption of the glass limits the accuracy of the divergence at high power. It depends strongly on the hydroxyl content and has to be measured before the design is fixed.

As the next step we intend to build the laboratory set-up of Section 5 and to test these predictions, for which a small internal research fund will be secured so that a student can carry out the work.

## Disclosures

The author works at [redacted] and declares no other conflicts of interest. This work received no funding. The annex with the optical prescription and the data files of the traced random systems are not part of this version. A generative AI system (Claude, Anthropic) was used for calculations, figures and drafting of the text.